\documentclass[aps,pra,reprint,amsmath,amssymb,longbibliography]{revtex4-1}
\usepackage{graphicx}
\usepackage{amsthm,bm}
\usepackage[colorlinks=true,linkcolor=blue,citecolor=blue,urlcolor=blue]{hyperref}
\newcommand{\Tr}{\operatorname{Tr}}
\newcommand{\rank}{\operatorname{rank}}
\newcommand{\Var}{\operatorname{Var}}
\newcommand{\id}{\operatorname{id}}
\newcommand{\M}{\mathsf M}
\newcommand{\I}{\mathbb I}
\newcommand{\norm}[1]{\lVert#1\rVert}
\newcommand{\re}{\operatorname{Re}}
\newtheorem{theorem}{Theorem}
\newtheorem{lemma}[theorem]{Lemma}
\newtheorem{corollary}[theorem]{Corollary}
\newtheorem{proposition}[theorem]{Proposition}
\hypersetup{pdftitle={Quantum incompressibility with a binary classical reference},pdfauthor={Wei Song}}
\begin{document}
\title{Quantum incompressibility with a binary classical reference}
\author{Wei Song}
\email{wsong1@mail.ustc.edu.cn}
\affiliation{School of Physics and Materials Engineering, Hefei Normal University, Hefei 230601, China}
\author{Xiao-Lan Zong}\email{zxl@hfnu.edu.cn}
\affiliation{School of Physics and Materials Engineering, Hefei Normal University,
Hefei 230601, China}
\begin{abstract}
We investigate whether a quantum system associated with a binary classical variable can reduce its own dimension while approximately preserving their mutual information. We construct a class of quantum ensembles consisting of two equiprobable full-rank states. For these ensembles, any fixed fractional reduction in the quantum
dimension causes a loss of mutual information bounded below by a positive
constant independent of the source dimension. Hence, for any sufficiently
small fixed error tolerance, no finite output dimension suffices for all
binary ensembles. This resolves the binary classical case left open by
Wolff et al. Since a classical variable with only one possible value
carries no correlations, two values are minimal for this phenomenon.

\end{abstract}
\maketitle

\section{Introduction}
\label{sec:intro}

We are concerned with the following compression problem: for a quantum system correlated with a classical variable, how low can the dimension of the system be reduced while approximately preserving the mutual information between them? More specifically, can one give an upper bound on the compressed dimension based only on the number of values of the classical variable and the allowed mutual-information loss, without regard to the original dimension of the quantum system? For classical data, the alphabet-size upper bound in the information bottleneck problem guarantees the existence of such a bound~\cite{Hirche2020Alphabet}. In the quantum case, this question is related to dimension bounds for auxiliary quantum systems~\cite{Beigi2014Dimension}.

Some structural results are known for exact and asymptotic compression. The Koashi--Imoto decomposition characterizes which operations can keep a set of quantum states exactly invariant~\cite{Koashi2002Operations}, and this decomposition has also been used to determine the asymptotic compression rate for mixed-state sources~\cite{BaghaliKhanian2022General}. The dimension required for exact local compression of bipartite quantum states has also been characterized~\cite{Kato2025Exact}. However, these results do not answer the question here: when the dimension of the source system grows while the allowed error remains a fixed positive constant, can the compressed dimension have a uniform upper bound?

Wolff et al.\ showed that for quantum data such a uniform upper bound need not exist~\cite{Wolff2026Incompressible}. Their examples include two-dimensional quantum reference systems and classical reference systems with at least three values. Whether this incompressibility phenomenon also occurs when the classical reference system has only two values remained unresolved. It is worth noting that not all pairs of states are hard to compress: if both conditional states are proportional to projectors, then the Jordan lemma can be used to restrict the output dimension to a range independent of the initial dimension while allowing a certain mutual-information loss~\cite{Wolff2026Incompressible}.

Some earlier compression studies adopted different error criteria. Anshu, Leung, and Touchette gave compression lower bounds for two equiprobable commuting states. They used local trace-distance reconstruction error, averaged over the classical label~\cite{Anshu2022Incompressibility}. For the family of almost incompressible states they constructed, although the allowed error does not vary with the encoding block length, it decreases as the dimension of the source system grows. Bluhm, Rauber, and Wolf required that, after compression and decompression, the expectation values of specified observables deviate only slightly for all input states, while allowing classical side information that is not counted in the compression cost~\cite{Bluhm2018Compression}. They found incompressible examples consisting of two observables and proved that, for each fixed example, a sufficiently small allowed error still cannot reduce the compressed dimension. The error threshold may depend on the example and need not be bounded
away from zero as the dimension increases. Kuroiwa derived structural
constraints on channels that approximately preserve two quantum
states~\cite{Kuroiwa2021Thesis}. Kuroiwa and Leung also showed that allowing a per-copy trace-norm
reconstruction error can lower the blind compression rate when the
exact state structure is unstable under small perturbations
~\cite{Kuroiwa2023Rate}. Here we measure the error by the loss of
mutual information.

This paper constructs a family of binary quantum ensembles, each consisting of two equiprobable full-rank states, and the condition numbers of the two states both have a uniform upper bound independent of the dimension. We prove that for such ensembles, reducing the dimension of the quantum system by a fixed fraction necessarily causes a certain loss of mutual information, and the positive lower bound on the loss is independent of the initial dimension. Therefore, even if the allowed error is already fixed to a sufficiently small positive constant, one cannot give an output-dimension upper bound independent of the source-system dimension for all binary ensembles.

The proof uses quantum expanders and universal recovery maps, which also enter the argument of Ref.~\cite{Wolff2026Incompressible}. The unitary operators needed to construct the quantum expander come from~\cite{Hastings2007Expanders}, and the recovery map comes from~\cite{Junge2018Recovery}. We place the unitary-operator constraint required for the proof in the average state of the two states, so this average state is not the maximally mixed state. Then we consider channels that exactly preserve the average state and whose Kraus operators have restricted rank, and estimate the error they produce when acting on the two conditional states. The resulting lower bound on the mutual-information loss has the same quadratic form as the lower bounds in existing proofs. The construction in this paper shows that such a lower bound can also be obtained using only two classical labels.

\section{Compression task and main result}
\label{sec:result}
This paper considers only finite-dimensional Hilbert spaces. We use $\M_d$ to denote the space of complex $d\times d$ matrices, with the trace and Schatten norms taken under the unnormalized convention. The Hilbert--Schmidt inner product is defined as $\langle A,B\rangle=\Tr(A^\dagger B)$. The dagger denotes the adjoint of a matrix, while a star denotes the adjoint of a linear map with respect to this inner product. We use $S$ to denote the von Neumann entropy and $D(\rho\Vert\sigma)$ to denote the quantum relative entropy, both measured in bits; $\ln$ denotes the natural logarithm. Throughout this paper, a channel means a completely positive and trace-preserving linear map (CPTP map).

Consider the binary classical--quantum state
\begin{equation}
 \omega_{XB}=\frac12\sum_{x=0}^1|x\rangle\langle x|\otimes\rho_x,
 \label{eq:cq}
\end{equation}
where $\rho_0,\rho_1\in\M_d$ are density matrices. The encoder can act only on the quantum system $B$ and has no access to the classical system $X$. The encoding process is described by a channel $T:\M_d\to\M_D$, whose output is a memory system $C$ of dimension $D$. The encoding channel may be designed according to the known ensemble, but the same channel must be used regardless of which classical label the input corresponds to. We take the mutual-information loss caused by compression as the error:
\begin{align}
 \Delta_T
 &=I(X:B)_\omega-I(X:C)_{(\id_X\otimes T)(\omega)}\nonumber\\
 &=\chi(\rho_0,\rho_1)-\chi(T\rho_0,T\rho_1),
 \label{eq:loss}
\end{align}
where
\begin{equation}
 \chi(\rho_0,\rho_1)
 =S\!\left(\frac{\rho_0+\rho_1}{2}\right)
 -\frac{S(\rho_0)+S(\rho_1)}2.
\end{equation}
Here, $D$ is the dimension of the entire memory space retained after compression, and any classical record must also be counted in it. The compression performance is measured directly by the information retained in system $C$; there is no need to introduce a decoder in this criterion. The model does not allow entanglement assistance; the recovery channel in the following is used only for the proof.

\begin{theorem}[Binary quantum incompressibility]
\label{thm:main}
For every sufficiently large integer $n$, one can find two full-rank states $\rho_0,\rho_1$ on $\mathbb C^d$, where $d=4n$, such that for any channel $T:\M_d\to\M_D$ with $1\le D\le d$,
\begin{equation}
 \Delta_T\ge c_*\left(1-\frac Dd\right)^2,
 \qquad c_*:=\frac1{64\cdot10^{12}\ln2}.
 \label{eq:main}
\end{equation}
The two states can also simultaneously satisfy
\begin{equation}
 \frac{\I_d}{5d}\le\rho_x\le\frac{12\I_d}{5d},
 \qquad x=0,1.
 \label{eq:spectra}
\end{equation}
\end{theorem}

We have not optimized the constant $c_*$; the key point is that it is positive and does not change with the dimension $d$. For example, when the system is compressed to $D\le d/2$, at least $c_*/4$ bits of mutual information are lost. Conversely, if one requires $\Delta_T\le\varepsilon<c_*$, then the output dimension must satisfy
\begin{equation}
 D\ge d\left(1-\sqrt{\varepsilon/c_*}\right).
 \label{eq:memory}
\end{equation}

\begin{corollary}
\label{cor:no-bound}
There does not exist a finite dimension upper bound $D(\varepsilon)$ depending only on the error tolerance such that for any binary classical--quantum source and any $\varepsilon>0$, one can find a compression channel with output dimension at most $D(\varepsilon)$ and mutual-information loss at most $\varepsilon$.
\end{corollary}
\begin{proof}
Fix $0<\varepsilon<c_*/4$ and suppose that such an upper bound exists. Choose from the family of state pairs given by the theorem an example satisfying $d\ge2D(\varepsilon)$. For this example, any channel with output dimension at most $D(\varepsilon)$ causes a mutual-information loss of at least $c_*/4$, and hence cannot satisfy $\Delta_T\le\varepsilon$, a contradiction.
\end{proof}

The above theorem concerns the family of state pairs constructed in this paper. Other binary ensembles may still be compressible to a system whose dimension does not depend on the source dimension. The reference system $X$ in Eq.~\eqref{eq:cq} is classical: there is no quantum coherence between its two labels.

\section{Construction of the signal pair}
\label{sec:construction}
For $Z\in\M_m$, define
\begin{equation}
 \Var_m(Z):=\norm Z_2^2-\frac{|\Tr Z|^2}{m}
 =\min_{z\in\mathbb C}\norm{Z-z\I_m}_2^2.
 \label{eq:variance}
\end{equation}
By Hastings' random unitary expander theorem~\cite{Hastings2007Expanders}, for sufficiently large $n$, one can find unitary operators $U,V\in\mathrm U(n)$ such that every complex matrix $Z\in\M_n$ satisfies
\begin{equation}
 \norm{[U,Z]}_2^2+\norm{[V,Z]}_2^2
 \ge\gamma\Var_n(Z),\qquad \gamma=\frac14.
 \label{eq:expander}
\end{equation}
To explain the origin of the constant $\gamma=1/4$, consider the map
\begin{equation}
 \mathcal Q(Z)=\frac14\bigl(UZU^\dagger+U^\dagger ZU
                  +VZV^\dagger+V^\dagger ZV\bigr).
\end{equation}
Hastings' result guarantees that for every sufficiently large $n$, one can choose $U,V$ such that the self-adjoint map $\mathcal Q$ has spectral radius less than $15/16$ on the subspace of traceless matrices. In the following, only this conclusion of the random unitary construction is needed. The left-hand side of Eq.~\eqref{eq:expander} can be written as $4\langle Z,(\id-\mathcal Q)Z\rangle$. Since $\mathcal Q$ preserves scalar matrices, combining this with the above spectral radius bound yields Eq.~\eqref{eq:expander} with $\gamma=1/4$.

Define on $\mathbb C^4\otimes\mathbb C^n$
\begin{equation}
 G=\I_d+\frac16
 \begin{pmatrix}
 0&\I_n&\I_n&\I_n\\
 \I_n&0&U&V\\
 \I_n&U^\dagger&0&0\\
 \I_n&V^\dagger&0&0
 \end{pmatrix},\qquad d=4n,
 \label{eq:G}
\end{equation}
and
\begin{equation}
 H=\operatorname{diag}\!\left(\frac15,\frac25,\frac35,\frac45\right)
       \otimes\I_n.
 \label{eq:H}
\end{equation}
In the block matrix written explicitly in Eq.~\eqref{eq:G}, each block row has at most three nonzero blocks, and these nonzero blocks are all unitary matrices; hence its operator norm is at most three. Therefore
\begin{equation}
 \alpha\I_d\le G\le\beta\I_d,
 \qquad \alpha=\frac12,\quad\beta=\frac32.
 \label{eq:Gbounds}
\end{equation}
Let
\begin{align}
 \sigma&=G/d,\nonumber\\
 \rho_0&=2\sigma^{1/2}H\sigma^{1/2},\nonumber\\
 \rho_1&=2\sigma^{1/2}(\I_d-H)\sigma^{1/2}.
 \label{eq:states}
\end{align}
The four diagonal blocks of $G$ are all $\I_n$, so $\Tr G=d$ and $\Tr GH=d/2$. This shows that the operators defined in Eq.~\eqref{eq:states} are all density matrices, and the average state of $\rho_0$ and $\rho_1$ is exactly $\sigma$. Since both $H$ and $\I_d-H$ lie between $\I_d/5$ and $4\I_d/5$, combining this with Eq.~\eqref{eq:Gbounds} gives the spectral bounds in Eq.~\eqref{eq:spectra}.

Let $P$ be the pinching map with respect to the four eigenspaces of $H$, that is, it keeps the four diagonal blocks and sets the remaining blocks to zero. The following proof uses two properties of $G$ and $H$. The first property gives a spectral gap inequality satisfied by block-diagonal matrices.

\begin{lemma}[Block spectral gap]
\label{lem:graph}
For any block-diagonal matrix $A=\operatorname{diag}(A_0,A_1,A_2,A_3)$, where each block $A_a\in\M_n$ can be an arbitrary complex matrix,
\begin{equation}
 \Var_d(A)\le3492\norm{[G,A]}_2^2.
 \label{eq:poincare}
\end{equation}
\end{lemma}
The proof is given in Appendix~\ref{app:graph}. The second property follows by direct computation from Eq.~\eqref{eq:G}:
\begin{equation}
 P(G^2)=\operatorname{diag}\!\left(
 \frac{13}{12},\frac{13}{12},\frac{19}{18},\frac{19}{18}
 \right)\otimes\I_n.
 \label{eq:central}
\end{equation}
It is clear that each diagonal block of $P(G^2)$ is a scalar multiple of the identity matrix. Therefore, for any block-diagonal matrix $A$,
\begin{equation}
 \Tr G^2AA^\dagger=\Tr G^2A^\dagger A.
 \label{eq:blocktrace}
\end{equation}
This equality only requires that the weight within each block be scalar; it does not require the weights of different blocks to be the same.

In the above construction, the average state is not the maximally mixed state. Indeed, if the average of two equiprobable states were $\I_d/d$, then $\rho_1=2\I_d/d-\rho_0$, and the two states would necessarily commute. In Eq.~\eqref{eq:states}, we place the unitary-operator constraint required for the proof in the average state, while the relative weights are given by $H$. Here, the four eigenspaces of $H$ are subspaces inside the quantum system, and there are always only two classical labels.

\section{An estimate for channels preserving the average}
\label{sec:rigidity}

This section studies channels that exactly preserve the average state $\sigma$. We will prove that if a channel has a Kraus representation in which every Kraus operator has rank at most $D$, then the average error it causes on the two conditional states has a lower bound determined by $D/d$.

\begin{lemma}[Weighted rigidity]
\label{lem:rigidity}
For the states defined in Eq.~\eqref{eq:states}, let $\mathcal E:\M_d\to\M_d$ be a channel satisfying $\mathcal E(\sigma)=\sigma$ and having a Kraus representation
\begin{equation}
 \mathcal E(Z)=\sum_\ell K_\ell ZK_\ell^\dagger,
 \qquad\rank K_\ell\le D\le d.
\end{equation}
Define
\begin{equation}
 \delta:=\frac12\sum_{x=0}^1\norm{\rho_x-\mathcal E(\rho_x)}_1,
 \label{eq:delta}
\end{equation}
then
\begin{equation}
 \delta\ge\frac{1-D/d}{4\cdot10^6}.
 \label{eq:rigidity}
\end{equation}
\end{lemma}

Here $\delta$ is the average trace-norm error of the two equiprobable states. Under the usual definition of trace distance, it equals twice the average trace-distance error.

\begin{proof}
The proof is divided into four steps.

\emph{1. Construct a unital map.}
Define
\begin{equation}
 L_\ell=\sigma^{-1/2}K_\ell\sigma^{1/2},
 \qquad\Phi(Z)=\sum_\ell L_\ell ZL_\ell^\dagger.
\end{equation}
From $\mathcal E(\sigma)=\sigma$ and the trace-preserving property of $\mathcal E$, we obtain
\begin{equation}
 \Phi(\I_d)=\I_d,\qquad\Phi^*(\sigma)=\sigma,
 \qquad\Phi^*(G)=G.
 \label{eq:invariance}
\end{equation}
At the same time,
\begin{equation}
 \rank L_\ell\le D,
 \qquad\sum_\ell\norm{L_\ell}_2^2=d.
 \label{eq:ranknormalization}
\end{equation}
The rest of the proof only needs the relations in Eq.~\eqref{eq:invariance}; it is not necessary to assume that $\Phi$ is trace-preserving.

\emph{2. Control the off-diagonal blocks.}
Let $F=H-\I_d/2$, and define
\begin{equation}
 Y=\sigma^{1/2}\bigl(H-\Phi(H)\bigr)\sigma^{1/2}.
\end{equation}
Since $\rho_1=2\sigma-\rho_0$ and $\mathcal E$ preserves $\sigma$, the error operators of the two states satisfy $\rho_1-\mathcal E(\rho_1)=-[\rho_0-\mathcal E(\rho_0)]$. Therefore
\begin{equation}
 \norm Y_1=\delta/2,\qquad\norm F_\infty=3/10.
 \label{eq:Ynorm}
\end{equation}
Expanding the commutator and then using Eq.~\eqref{eq:invariance}, we obtain
\begin{align}
 q&:=\sum_\ell\Tr\sigma[H,L_\ell][H,L_\ell]^\dagger\nonumber\\
  &=2\re\Tr\sigma H\bigl(H-\Phi(H)\bigr)\nonumber\\
  &=2\re\Tr\sigma^{1/2}F\sigma^{-1/2}Y.
 \label{eq:energy}
\end{align}
The last step uses $\Tr\sigma(H-\Phi(H))=0$ and the cyclicity of the trace. Combining the spectral bounds for $\sigma$ with the duality of Schatten norms, we obtain
\begin{align}
 \frac\alpha d\sum_\ell\norm{[H,L_\ell]}_2^2
 &\le q\nonumber\\
 &\le\sqrt{\beta/\alpha}\norm F_\infty\delta
   =\frac{3\sqrt3}{10}\delta.
 \label{eq:energybound}
\end{align}
Write $L_\ell$ as
\begin{equation}
 A_\ell=P(L_\ell),\qquad W_\ell=L_\ell-A_\ell,
 \label{eq:AW}
\end{equation}
where $A_\ell$ keeps the diagonal blocks and $W_\ell$ contains the remaining blocks. Define
\begin{equation}
 e=\sum_\ell\norm{W_\ell}_2^2,\qquad\eta=e/d.
 \label{eq:offdiag}
\end{equation}
The distinct eigenvalues of $H$ differ by at least $g=1/5$, so
\begin{equation}
 g^2 e\le\sum_\ell\norm{[H,L_\ell]}_2^2.
\end{equation}
From Eq.~\eqref{eq:energybound}, we obtain
\begin{equation}
 \eta\le15\sqrt3\,\delta\le26\delta.
 \label{eq:eta}
\end{equation}

\emph{3. Control the commutator with $G$.}
Define
\begin{equation}
 S_0:=\sum_\ell\norm{[G,A_\ell]}_2^2.
\end{equation}
We first prove
\begin{align}
 S_0={}&4\re\sum_\ell\Tr[G,A_\ell^\dagger]GW_\ell\nonumber\\
 &+2\sum_\ell\Tr GW_\ell^\dagger GW_\ell
 -2\sum_\ell\Tr G^2W_\ell W_\ell^\dagger.
 \label{eq:cancellation}
\end{align}
Let
\begin{equation}
 M=\sum_\ell A_\ell A_\ell^\dagger,
 \qquad\Psi(Z)=\sum_\ell A_\ell ZA_\ell^\dagger.
\end{equation}
Using Eq.~\eqref{eq:blocktrace}, we have
\begin{equation}
 S_0=2\Tr G^2M-2\Tr G\Psi^*(G).
\end{equation}
Substituting $L_\ell=A_\ell+W_\ell$ into $\Phi^*(G)=G$ and expanding yields
\begin{align}
 S_0={}&2\Tr G^2(M-\I_d)
       +4\re\sum_\ell\Tr GA_\ell^\dagger GW_\ell\nonumber\\
      &+2\sum_\ell\Tr GW_\ell^\dagger GW_\ell.
 \label{eq:stationaryexpand}
\end{align}
On the other hand, multiplying both sides of $\Phi(\I_d)=\I_d$ by $G^2$ and taking the trace gives
\begin{align}
 2\Tr G^2(M-\I_d)
 ={}&-4\re\sum_\ell\Tr A_\ell^\dagger G^2W_\ell\nonumber\\
    &-2\sum_\ell\Tr G^2W_\ell W_\ell^\dagger.
 \label{eq:unitalexpand}
\end{align}
Substituting Eq.~\eqref{eq:unitalexpand} into Eq.~\eqref{eq:stationaryexpand} gives Eq.~\eqref{eq:cancellation}.

We now estimate the terms on the right-hand side of this identity. The absolute value of the first term is at most $4\beta\sqrt{S_0e}$. The remaining two terms can be estimated using
\begin{align}
 \Tr GW^\dagger GW&\le\beta^2\norm W_2^2,\nonumber\\
 \Tr G^2WW^\dagger&\ge\alpha^2\norm W_2^2.
\end{align}
Therefore
\begin{equation}
 S_0\le4\beta\sqrt{S_0e}+2(\beta^2-\alpha^2)e
       =6\sqrt{S_0e}+4e.
 \label{eq:quadratic}
\end{equation}
When $e=0$, the above inequality directly gives $S_0=0$. When $e>0$, treating it as a quadratic inequality in $\sqrt{S_0/e}$ gives
\begin{equation}
 S_0\le(22+6\sqrt{13})e\le44e.
 \label{eq:linear}
\end{equation}
This yields a linear upper bound on $S_0$ in terms of $e$. Here, the linear terms in $W_\ell$ have been absorbed into the commutator term in Eq.~\eqref{eq:cancellation}.

\emph{4. Use the rank constraint to complete the proof.}
$P$ is the orthogonal projection with respect to the Hilbert--Schmidt inner product, and $\Tr W_\ell=0$. Therefore, by Lemma~\ref{lem:graph} and Eq.~\eqref{eq:linear},
\begin{align}
 \sum_\ell\Var_d(L_\ell)
 &=\sum_\ell\Var_d(A_\ell)+e\nonumber\\
 &\le3492S_0+e\le153649e.
 \label{eq:varupper}
\end{align}
On the other hand, every matrix $L$ of rank at most $D$ satisfies
\begin{equation}
 |\Tr L|\le\norm L_1\le\sqrt D\norm L_2.
\end{equation}
Combining this with Eq.~\eqref{eq:ranknormalization}, we obtain
\begin{equation}
 \sum_\ell\Var_d(L_\ell)\ge(1-D/d)d.
 \label{eq:varlower}
\end{equation}
Combining Eqs.~\eqref{eq:eta}, \eqref{eq:varupper}, and~\eqref{eq:varlower} gives
\begin{equation}
 1-D/d\le153649\eta\le3994874\delta
                  \le4\cdot10^6\delta.
\end{equation}
This proves the required lower bound.
\end{proof}

\section{Proof of the main result}
\label{sec:recovery}

\begin{proof}[Proof of Theorem~\ref{thm:main}]
Take the two states in Eq.~\eqref{eq:states} and consider an arbitrary channel $T:\M_d\to\M_D$. Let $\tau=T(\sigma)$. Since the supports of both output states $T(\rho_x)$ are contained in $\operatorname{supp}\tau$, we can restrict the output space to this subspace without increasing the output dimension.

By the universal recovery theorem of Junge et al.~\cite{Junge2018Recovery}, there exists a recovery channel $R$ such that
\begin{equation}
 R(\tau)=\sigma,
 \label{eq:exactaverage}
\end{equation}
and simultaneously for $x=0,1$,
\begin{align}
 \Delta_x&:=D(\rho_x\Vert\sigma)
       -D(T\rho_x\Vert\tau)\nonumber\\
 &\ge-2\log_2\mathsf F(\rho_x,RT\rho_x).
 \label{eq:recoverytheorem}
\end{align}
Here, $\mathsf F(a,b)=\norm{\sqrt a\sqrt b}_1$ is the square-root
fidelity. The same recovery channel $R$ applies to both conditional
states, since it depends only on $T$ and $\sigma$. If necessary, $R$ can be extended to the original output space by sending inputs on the orthogonal complement of $\operatorname{supp}\tau$ to some fixed state. The extended map is still completely positive and trace-preserving.

Using the relative-entropy expression for the Holevo information, we have
\begin{equation}
 \Delta_T=\frac12(\Delta_0+\Delta_1).
\end{equation}
Then, from the inequality between fidelity and trace distance, together with $1-2^{-t}\le(\ln2)t$, we obtain
\begin{align}
 \norm{\rho_x-RT\rho_x}_1
 &\le2\sqrt{1-\mathsf F(\rho_x,RT\rho_x)^2}\nonumber\\
 &\le2\sqrt{(\ln2)\Delta_x}.
\end{align}
Let $\mathcal E=R\circ T$. Averaging the errors of the two states and using the concavity of the square-root function, we obtain
\begin{equation}
 \delta\le2\sqrt{(\ln2)\Delta_T},
 \label{eq:deltaloss}
\end{equation}
where $\delta$ is defined in Eq.~\eqref{eq:delta}.

Next, apply Lemma~\ref{lem:rigidity}. Choose Kraus representations of $T$ and $R$,
$T(Z)=\sum_aT_aZT_a^\dagger$ and
$R(Y)=\sum_bR_bYR_b^\dagger$.
Then $K_{ba}=R_bT_a$ form a set of Kraus operators for $\mathcal E$, and the rank of each operator is at most $D$. Meanwhile, Eq.~\eqref{eq:exactaverage} gives $\mathcal E(\sigma)=\sigma$, so all conditions of the lemma are satisfied. Combining this with Eq.~\eqref{eq:deltaloss} yields
\begin{equation}
 1-D/d\le8\cdot10^6\sqrt{(\ln2)\Delta_T}.
\end{equation}
Squaring both sides and rearranging gives Eq.~\eqref{eq:main}. The spectral bounds for the two states have already been proved in Section~\ref{sec:construction}.
\end{proof}

\section{Discussion and conclusion}
\label{sec:conclusion}

The constant factors in Theorem~\ref{thm:main} still have room for improvement; in particular, one may try to improve the norm estimates for block-diagonal matrices. The optimal dependence of the mutual-information loss lower bound on the dimension-reduction ratio is also not yet clear.

Appendix~\ref{app:criterion} gives a set of sufficient conditions on $G$ and $H$. As long as these conditions are satisfied, the proof method of this paper can be followed. It is worth further investigating whether other families of states satisfying these conditions can be found, and which conditions can be relaxed.

This paper obtains the required expansion property through existence results for random unitary operators. If these unitary operators could be chosen deterministically and the associated channel $\mathcal Q$ could be shown to have a spectral gap bounded below by a positive constant independent of the dimension, the construction of the state family would become more explicit. Numerical calculations in small dimensions could help assess the tightness of the bound. Such calculations alone would not establish
a dimension-independent lower bound.

In the model of this paper, all classical registers retained after compression are counted in the output dimension. If the encoder were allowed to know the preparation label, a two-dimensional classical memory would suffice for the mutual-information criterion used here. For the equiprobable labels considered here, the encoder can randomly flip the label with probability $q\in[0,1/2]$, chosen so that $1-h_2(q)=I(X:B)_\omega$, where $h_2$ is the binary entropy in bits. The output then preserves the mutual information exactly. Allowing classical memory space that is not counted in the cost, or pre-shared entanglement, requires a separate analysis. Joint compression of multiple copies of a fixed source is likewise a question that requires separate study. The estimates derived in this paper are valid for the single-copy channel compression model introduced in Section~\ref{sec:result}.

\appendix
\section{Proof of the block spectral-gap estimate}
\label{app:graph}

For a block-diagonal matrix $A$, define
\begin{align}
 E_A={}&\sum_{a=1}^3\norm{A_a-A_0}_2^2
       +\norm{UA_2-A_1U}_2^2\nonumber\\
      &+\norm{VA_3-A_1V}_2^2.
 \label{eq:edgeenergy}
\end{align}
$G$ has five pairs of nonzero off-diagonal blocks. For each pair, the two corresponding blocks in $[G,A]$ have the same Hilbert--Schmidt norm, and therefore
\begin{equation}
 \norm{[G,A]}_2^2=E_A/18.
 \label{eq:edge}
\end{equation}
Taking the pair involving $U$ and $U^\dagger$ as an example, the two corresponding commutator blocks can be obtained from each other by multiplying by unitary matrices on the left and right, and unitary transformations do not change the Hilbert--Schmidt norm. Here it is not necessary to assume that the blocks $A_a$ are Hermitian.

Writing the commutator as
\begin{align}
 [A_0,U]={}&(A_0-A_1)U+(A_1U-UA_2)\nonumber\\
           &+U(A_2-A_0),
\end{align}
and making a similar decomposition for $V$, we obtain
\begin{equation}
 \norm{[A_0,U]}_2^2+\norm{[A_0,V]}_2^2\le6E_A.
\end{equation}
Then, from Eq.~\eqref{eq:expander}, we get $\Var_n(A_0)\le6E_A/\gamma$. Taking $z=\Tr A_0/n$, we have
\begin{align}
 \Var_d(A)
 &\le\sum_{a=0}^3\norm{A_a-z\I_n}_2^2\nonumber\\
 &\le2\sum_{a=1}^3\norm{A_a-A_0}_2^2+8\Var_n(A_0)\nonumber\\
 &\le(2+48/\gamma)E_A\le194E_A.
\end{align}
Combining this with Eq.~\eqref{eq:edge} completes the proof of Lemma~\ref{lem:graph}.

\section{A general weighted criterion}
\label{app:criterion}

Under the following more general conditions, the above proof still holds. Let Hermitian matrices $G,H\in\M_d$ satisfy
\begin{gather}
 \alpha\I_d\le G\le\beta\I_d,\quad\Tr G=d,
 \quad 0<H<\I_d,\nonumber\\
 \Tr GH=d/2,
 \label{eq:generalassumptions}
\end{gather}
where $\alpha>0$. Define $\sigma,\rho_0,\rho_1$ as in Eq.~\eqref{eq:states}, and let $P$ denote the pinching map with respect to the eigenspaces of $H$. Assume that $H$ has at least two distinct eigenvalues, and that the minimum gap between distinct eigenvalues is $g>0$. Let
\begin{equation}
 h=\min_{t\in\mathbb R}\norm{H-t\I_d}_\infty.
\end{equation}
Further assume that $P(G^2)$ is a scalar multiple of the identity on each eigenspace of $H$, and that every matrix $A$ satisfying $A=P(A)$ obeys
\begin{equation}
 \Var_d(A)\le\kappa\norm{[G,A]}_2^2.
 \label{eq:generalpoincare}
\end{equation}

\begin{proposition}
\label{prop:general}
Under the above conditions, every channel $T:\M_d\to\M_D$ with $D\le d$ satisfies
\begin{equation}
 \Delta_T\ge\frac{(1-D/d)^2}{4L^2\ln2},
 \label{eq:generalbound}
\end{equation}
where
\begin{align}
 b_{\alpha,\beta}
   &:=\left(2\beta+\sqrt{6\beta^2-2\alpha^2}\right)^2,\nonumber\\
 L&:=\bigl(1+\kappa b_{\alpha,\beta}\bigr)
           \frac{\sqrt{\beta/\alpha}\,h}{\alpha g^2}.
 \label{eq:generalconstant}
\end{align}
\end{proposition}

\begin{proof}
Consider a channel $\mathcal E$ that preserves $\sigma$ and admits a Kraus representation with $\rank K_\ell\le D$ for every $\ell$. Construct the corresponding unital map $\Phi$ by the method in the proof of Lemma~\ref{lem:rigidity}. Choose $t_*$ that minimizes $\norm{H-t\I_d}_\infty$, and let $F=H-t_*\I_d$. We use $F$ only in the error estimate; $H$ and the two conditional
states remain unchanged. Since $\Phi(\I_d)=\I_d$, we have $F-\Phi(F)=H-\Phi(H)$ and $[F,L_\ell]=[H,L_\ell]$. Substituting $\norm F_\infty=h$ into the derivation of Eq.~\eqref{eq:eta} gives
\begin{equation}
 \frac ed\le\frac{\sqrt{\beta/\alpha}\,h}{\alpha g^2}\delta.
\end{equation}
Because $P(G^2)$ is scalar on each eigenspace, Eq.~\eqref{eq:blocktrace} still holds. Therefore, the same cancellation identity gives
\begin{equation}
 S_0\le4\beta\sqrt{S_0e}+2(\beta^2-\alpha^2)e.
\end{equation}
Solving this inequality yields $S_0\le b_{\alpha,\beta}e$. Using the estimate for block-diagonal matrices and the rank constraint, we obtain $1-D/d\le L\delta$. Finally, as in the proof of the main theorem, using the same recovery channel for both states and combining with Eq.~\eqref{eq:deltaloss} gives Eq.~\eqref{eq:generalbound}.
\end{proof}

If one considers a family of constructions with growing dimension, the above parameters need to satisfy uniform bounds. Specifically, if $\alpha$ and $g$ have positive lower bounds independent of the dimension, and $\beta$, $h$, and $\kappa$ have finite upper bounds independent of the dimension, then the coefficient in Eq.~\eqref{eq:generalbound} also has a positive lower bound independent of the dimension. Obtaining these estimates for only one fixed pair of states does not guarantee that this conclusion still holds as the dimension grows.

\end{document}